\documentclass[conference, letterpaper]{IEEEtran}
\IEEEoverridecommandlockouts

\usepackage[
    letterpaper,
    left=0.625in,
    right=0.625in,
    top=0.75in,
    bottom=1.0in,
    columnsep=0.25in
]{geometry}
\usepackage[normalem]{ulem}
\usepackage[hidelinks]{hyperref}
\usepackage{cite}
\usepackage{amsmath,amssymb,amsfonts}
\usepackage{algorithm}
\usepackage{algorithmic}
\usepackage{graphicx}
\usepackage{textcomp}
\usepackage{xcolor}
\usepackage{booktabs}
\usepackage{array}
\usepackage{float}
\usepackage{multirow}
\usepackage{flushend}
\usepackage{eso-pic}
\usepackage{url}

\makeatletter\@secpenalty=0\makeatother
\begin{document}
\bstctlcite{IEEEexample:BSTcontrol}

\title{Integrating SRAM Physical Unclonable Functions into IEEE C37.118 for Secure Synchrophasor Communication
\thanks{This material is based upon work supported by the U.S. Department of Energy, Office of Cybersecurity, Energy Security, and Emergency Response (CESER), under Award Number DE-CR0000050. This report was prepared as an account of work sponsored by an agency of the United States Government. Neither the United States Government nor any agency thereof, nor any of their employees, makes any warranty, express or implied, or assumes any legal liability or responsibility for the accuracy, completeness, or usefulness of any information, apparatus, product, or process disclosed, or represents that its use would not infringe privately owned rights. Reference herein to any specific commercial product, process, or service by trade name, trademark, manufacturer, or otherwise does not necessarily constitute or imply its endorsement, recommendation, or favoring by the United States Government or any agency thereof. The views and opinions of authors expressed herein do not necessarily state or reflect those of the United States Government or any agency thereof.}
}

\author{
    \IEEEauthorblockN{
        Swodesh Sharma\IEEEauthorrefmark{1},
        Syed Talha Imam\IEEEauthorrefmark{3},
        Sumit Paudyal\IEEEauthorrefmark{1}, and
        Arslan Munir\IEEEauthorrefmark{3}
    }
    \IEEEauthorblockA{\IEEEauthorrefmark{1}\textit{Florida International University}, Miami, FL, USA}
    \IEEEauthorblockA{\IEEEauthorrefmark{3}\textit{Florida Atlantic University}, Boca Raton, FL, USA}
    \IEEEauthorblockA{
    \{sshar152, spaudyal\}@fiu.edu,
    \{simam2025, arslanm\}@fau.edu
}
}
\maketitle

\begin{abstract}
Synchrophasor data collected by phasor measurement units (PMUs) support various applications including state estimation, oscillation monitoring, and wide-area protection. However, the widely used IEEE C37.118 protocol transmits these data without encryption or authentication. Existing security measures rely on cryptographic keys stored in the software of a gateway near the PMU, leaving those keys vulnerable to copying and reuse on another device. This paper presents a PMU security gateway whose identity is derived from a static random-access memory (SRAM) physical unclonable function (PUF), eliminating the need to store a long-term cryptographic key on the device. The PUF responses also support mutual authentication between the PMU and phasor data concentrator (PDC) during session establishment. The gateway obtains session keys from the PUF wrapper response and encrypts and authenticates each synchrophasor frame using the established symmetric key. It delivers standard frames to the PDC, requiring no changes to either the PMU or the PDC. The approach was evaluated on a hardware-in-the-loop (HIL) testbed using a commercial PMU. All frames were delivered unchanged across repeated key renewals. Case studies demonstrate median cryptographic processing took 0.54\% of the reporting interval, while total gateway handling added approximately 0.32~ms per frame. Every injected tampering, replay, and device-cloning attempt was rejected.
\end{abstract}
\vspace{5pt}

\section{Introduction}

\begin{figure*}[t]
    \centering
    \includegraphics[width=1\textwidth]{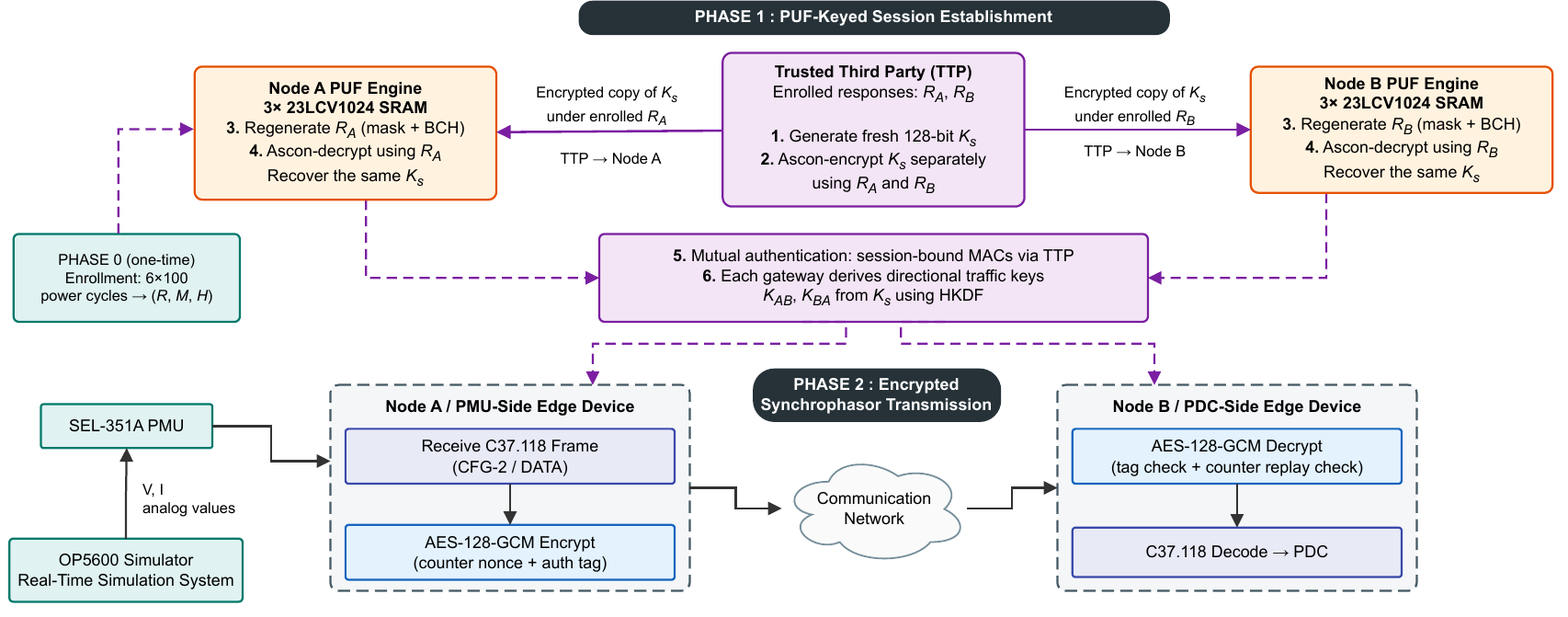}
    \caption{PUF-based protection of synchrophasor communication. Phase 0 enrolls each gateway once. Phase 1 establishes or renews a shared session key $K_s$ using each gateway's PUF response $R_x$, where $x \in \{A,B\}$. Phase 2 encrypts and authenticates each C37.118 frame using a traffic key derived from $K_s$.}
    \label{fig:overall}
    \vspace{-3mm}
\end{figure*}

Phasor measurement units (PMUs) report time-stamped voltage and current phasors, frequency, and rate of change of frequency multiple times every second. Phasor data concentrators (PDCs) align these measurements and forward them to applications such as state estimation, oscillation monitoring, and wide-area protection and control~\cite{phadke2017sync,c37247}. These applications rely on the measurements and their time tags, which reach the receiver exactly as the PMU produced them.
IEEE C37.118.2 defines the frame formats and command exchange for synchrophasor transmission but  provides  neither encryption nor mechanisms to authenticate senders or to verify frame integrity~\cite{6111222}. A network-level assessment of synchrophasor measurement devices identified exploitable weaknesses in field devices~\cite{10535186}, while reviews of power-system cyber attacks show that how attacks on communication networks can compromise the integrity, confidentiality, and authenticity of power grid data~\cite{10418207}. Such attacks can directly affect  monitoring of power grids. False data consistent with the network model can evade bad-data detection and bias state estimates~\cite{liu2011fdia}, while manipulated time tags can disrupt fault location and event analysis~\cite{zhang2013tsa}.

Several approaches have been developed to protect synchrophasor communication, including encryption, authentication, and intrusion detection~\cite{10352032}. IEC 61850-90-5 introduces security mechanisms for synchrophasor transport~\cite{7741343}, but most installed PMUs and PDCs continue to use C37.118. For these installations, a security gateway placed alongside the PMU can protect its communication link to the PDC~\cite{khan2017gateway}. Authentication and key-exchange protocols based on elliptic-curve cryptography have also been proposed for smart grid devices~\cite{hafeez2025secure}. These approaches, however, share a limitation that the device identity depends on a key stored in memory. If that key is extracted, it can be copied to another device~\cite{herder2014puf}. An attacker who obtains a copy of the gateway's stored secret can therefore use it on a second gateway that the control center may accept as genuine.
Physical unclonable functions (PUFs) offer an alternative to stored device secrets by exploiting manufacturing-induced physical variations. A PUF generates a device-specific response $R$ to an applied challenge $C$, forming a challenge-response pair (CRP) that can be enrolled and subsequently used for authentication. In static random-access memory (SRAM) PUFs, random transistor mismatches determine the power-up states of memory cells, producing a repeatable device-specific fingerprint~\cite{holcomb2009power}. The gateway reconstructs its secret from this fingerprint without storing a long-term cryptographic key on its secure digital (SD) card. 

This paper integrates the SRAM-PUF response extraction and mutual authentication scheme Device-Unique Feedback Traversal (DUFT)~\cite{imam2026duft} into a PMU gateway and evaluates it on a real-time power-system testbed. The contributions are as follows.
\begin{itemize}
\item A retrofit PMU gateway that encrypts and authenticates every C37.118 frame, configuration frames and time tags included, and authenticates peers and derives session keys from SRAM PUF responses using DUFT~\cite{imam2026duft}, leaving the PMU and PDC interfaces unchanged.
\item An HIL case study using a commercial PMU to assess delivery fidelity, processing delay, and reporting continuity during key renewal.
\item An evaluation of frame tampering and resistance to replay, together with a separate device-cloning test using a copy of the gateway's SD card on hardware with different SRAMs.
\end{itemize}

The remainder of this paper is organized as follows. Section~\ref{sec:method} describes the proposed protection, and Section~\ref{sec:case} presents the case study. Section~\ref{sec:results} reports the results, Section~\ref{sec:disc} discusses deployment, and Section~\ref{sec:concl} concludes the paper.

\section{Proposed PUF-Based Secure Synchrophasor Communication}\label{sec:method}
\subsection{System Overview}
A small single-board computer installed beside the PMU serves as the gateway. It connects to the PMU through a short local link and manages all outbound traffic, so the two devices form a single secured PMU unit. At the receiving end, another gateway accepts the protected stream and forwards standard C37.118 frames to the PDC. A trusted third party (TTP) located at the control center holds the enrolled PUF responses for each gateway and distributes session keys. The three operating phases are shown in Fig.~\ref{fig:overall}.

\begin{figure}[H]
\centering
\includegraphics[width=0.8\linewidth]{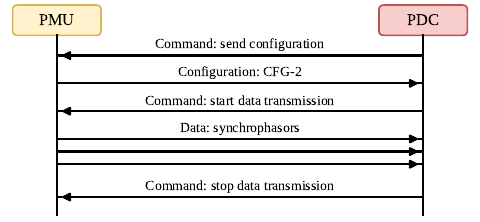}
\caption{Exchange of C37.118 commands/data between  PMU and PDC ~\cite{6111222}.}
\label{fig:handshake}
\vspace{-3mm}
\end{figure}

The C37.118 exchange between a PMU and a PDC is illustrated in Fig.~\ref{fig:handshake}~\cite{6111222}. First, the PDC requests the configuration, and the PMU returns a CFG-2 frame. The PDC then issues a command to begin transmission. Data frames continue at the configured reporting rate until a stop command is received. In the proposed system, the gateway beside the PMU sends these commands through the local link. As a result, commands remain local, and all CFG-2 and data frames are protected before they leave the secured PMU unit.

\subsection{SRAM PUF and Session Key Establishment}
\begin{figure}[t]
\centering
\includegraphics[width=0.92\linewidth]{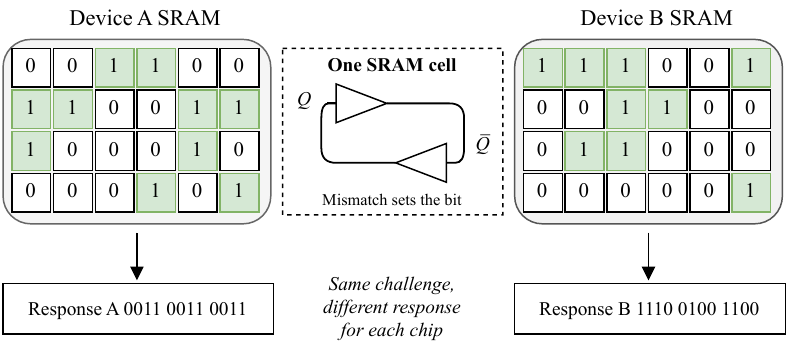}
\caption{Operating principle of an SRAM PUF. Transistor mismatch determines each cell's power-up value, causing different chips to return different responses to the same challenge.}
\label{fig:puf}
\vspace{-3mm}
\end{figure}

An SRAM cell contains two cross-coupled inverters. At power-up, both sides begin charging, and the stronger inverter determines the state in which the cell settles. This preference arises from random differences in transistor threshold voltage introduced during manufacturing, which are beyond direct control~\cite{holcomb2009power,guajardo2007fpga}. Each chip consequently produces device-specific pattern of 0s and 1s that cannot be reproduced by another chip~\cite{herder2014puf}, as Fig.~\ref{fig:puf} illustrates. Some cells are nearly balanced and can settle into different states on successive power-ups. Masking and error correction are therefore required to derive a usable secret~\cite{delvaux2015helper}.

Each gateway employs three SRAM chips connected through a shared serial bus. During enrollment, repeated power-up measurements identify stable SRAM cells, while error-correction data are generated to compensate for residual bit errors. DUFT constructs a response from a challenge comprising an initial address and traversal seed. As summarized in Algorithm~\ref{alg:duft}, each round reads the SRAMs at the current address, accumulates the response data $D$, and derives the next address by hashing the device-specific key $K_{\mathrm{dev}}$, traversal seed $s$, round index $i$, retry counter $c$, and stability mask $m$. Previously visited addresses are excluded to avoid repeated sampling. After $N_r=6$ rounds, BLAKE2s hashes the accumulated data to generate the 128-bit response $R$. Each 45-bit traversal address consists of three 15-bit SRAM addresses. The complete DUFT mechanism, including enrollment, collision handling, error correction, and entropy estimation, is described in~\cite{imam2026duft}.


\begin{algorithm}[!t]
\caption{DUFT Response Extraction (Simplified)~\cite{imam2026duft}}
\label{alg:duft}
\begin{algorithmic}[1]
\REQUIRE Challenge $C=s\|a$, rounds $N_r$, device key $K_{\mathrm{dev}}$
\ENSURE PUF response $R$
\STATE $D\gets\emptyset$; $V_j\gets\emptyset$ for each SRAM $j$
\FOR{$i=0$ to $N_r-1$}
    \STATE $D\gets \mathrm{Msram}(a)\|D$
    \STATE $m\gets\mathrm{Mask}(a)$; $c\gets0$
    \REPEAT
        \STATE $h\gets\mathrm{BLAKE2s}(K_{\mathrm{dev}}\|s\|i\|c\|m)$
        \STATE $a'\gets h\bmod 2^{w_A}$; $c\gets c+1$
    \UNTIL{all per-chip addresses in $a'$ are unvisited}
    \STATE Record per-chip addresses of $a'$ in $V_j$
    \STATE $a\gets a'$
\ENDFOR
\STATE \textbf{return} $R\gets\mathrm{BLAKE2s}(D)$
\end{algorithmic}
\end{algorithm}

For session establishment, we adopt the DUFT mutual authentication and key-establishment protocol~\cite{imam2026duft}. The TTP selects an enrolled challenge-response pair (CRP) for each gateway, generates a fresh 128-bit session key $K_s$, and encapsulates it separately under each gateway's PUF response $R_x$ using Ascon authenticated encryption. Each gateway reconstructs $R_x$ from its SRAMs to recover $K_s$, followed by mutual authentication using session-bound message authentication codes (MACs). The complete protocol, including freshness verification and key encapsulation, is detailed in~\cite{imam2026duft}.
For synchrophasor protection, HKDF derives separate directional traffic keys from $K_s$. Session keys are renewed every 60~s, with the previous key remaining active until the new session is confirmed to prevent transmission interruptions. The SRAMs are powered up at gateway initialization, and subsequent renewals reuse the retained power-up state for PUF response reconstruction.
\subsection{Frame Protection}
\begin{figure}[!t]
\centering
\includegraphics[width=0.8\linewidth]{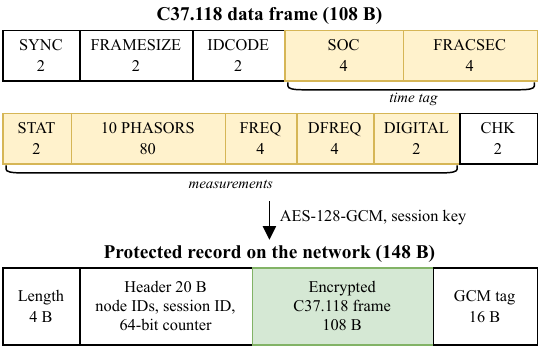}
\caption{Structure of a C37.118 data frame and its protected form for transmission between gateways.}
\label{fig:frame}
\vspace{-3mm}
\end{figure}

AES-128-GCM encrypts and authenticates every C37.118 frame, including configuration frames~\cite{nist80038d}. As shown in Fig.~\ref{fig:frame}, each protected record includes a 20-byte plaintext header contains device and session identifiers together with a 64-bit frame counter. The sending gateway encrypts the frame using a traffic key derived from the session key and generates a 128-bit authentication tag. The header is supplied as additional authenticated data, so the tag protects both the header and the encrypted frame. The counter also forms the GCM nonce, and the receiving gateway accepts a frame only if its counter exceeds the previous value. A frame that fails the tag check or the counter check is withheld from the PDC.

\subsection{Threat Model}
The threat model gives the attacker access to the network connecting the gateways, with the ability to read, modify, discard, replay, or inject any message. The attacker may also duplicate a gateway's storage and install the copy on other hardware. For the experiments, the sending gateway emulates the network attacker by inserting forged records alongside genuine traffic on the protected link. A third device, equipped with a copy of the sending gateway's SD card and its own SRAMs, represents the cloned gateway. The TTP is assumed to remain secure. This study does not address denial of service, invasive attacks on SRAM chips~\cite{helfmeier2013cloning}, or modeling attacks on PUF responses~\cite{ruhrmair2010modeling}.

\section{Case Study}\label{sec:case}

\subsection{IEEE 39-Bus System and HIL Testbed}
\begin{figure}[t]
\centering
\includegraphics[width=0.9\linewidth]{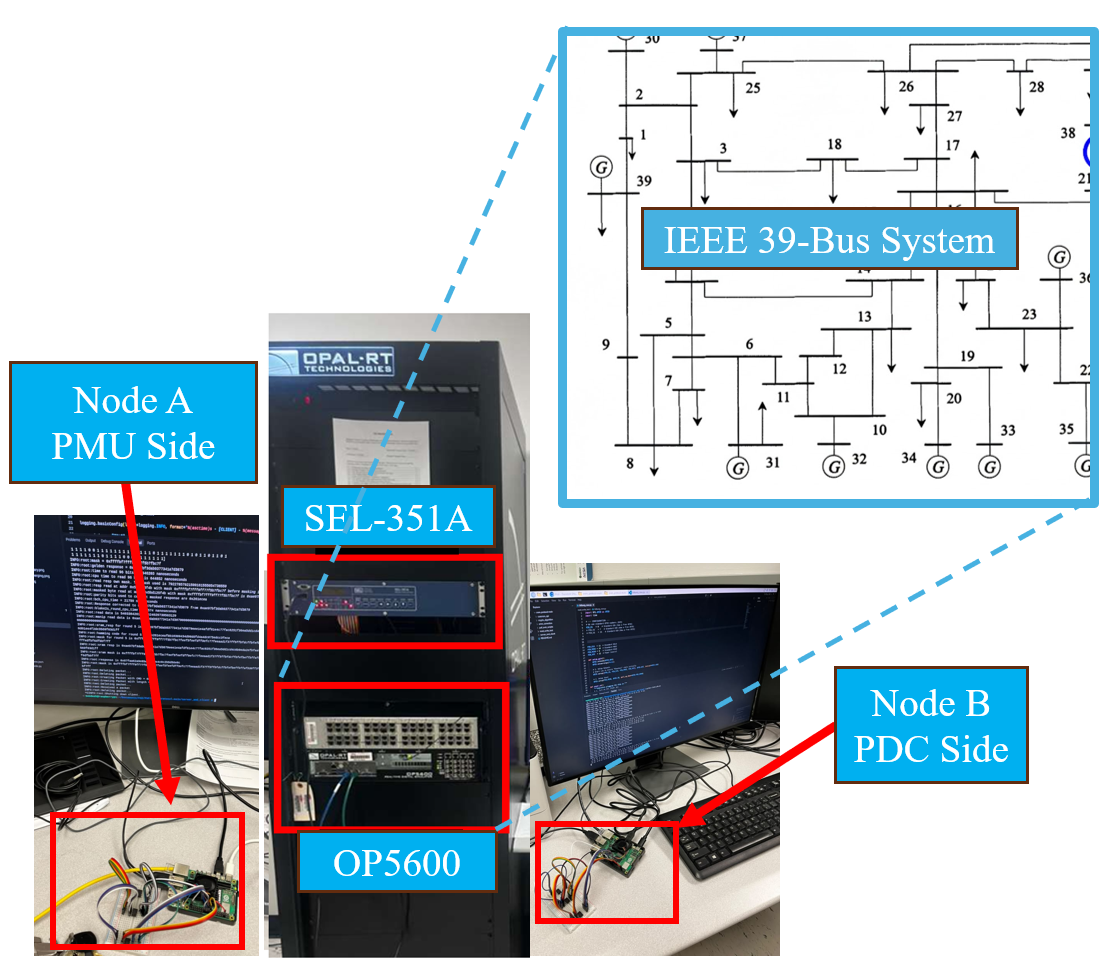}
\caption{HIL testbed with the IEEE 39-bus system running on the OP5600 and supplying  SEL-351A. Node A operates beside the PMU, and Node B operates at the PDC side.}
\label{fig:testbed}
\vspace{-3mm}
\end{figure}

The IEEE 39-bus system is simulated in real time on an OPAL-RT OP5600 using the eMEGASIM  solver and a 50~$\mu$s time step. The simulator's analog outputs supply scaled three-phase voltages and currents to the test port of an SEL-351A configured as PMU. The PMU sends synchrophasor measurements in C37.118 frames at 60~frames/s. Fig.~\ref{fig:testbed} shows the HIL arrangement. 

\subsection{Integration of the PUF Gateway with the HIL Testbed}
\begin{figure}[!t]
    \centering
    \includegraphics[width=0.9\linewidth]{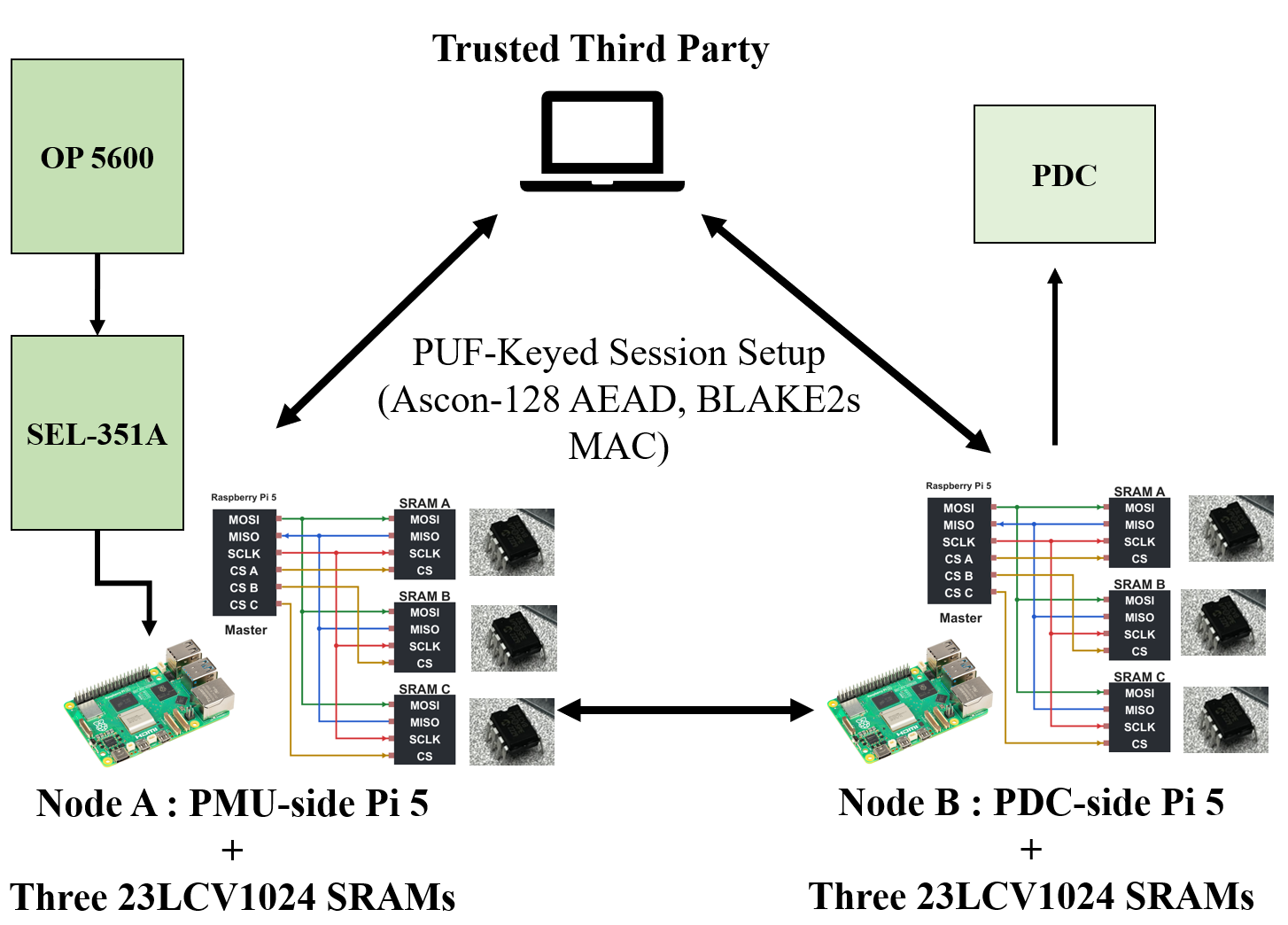}
    \caption{Secure synchrophasor gateway architecture. The OP5600 drives the SEL-351A, which sends C37.118 frames to Node A. Each node uses a Raspberry Pi 5 and three 23LCV1024 SRAMs. The trusted third party stores enrolled challenge–response pairs and supports PUF-keyed session establishment. AES-128-GCM protects frames between Nodes A and B; Node B authenticates and decrypts them for delivery to the PDC.}
    \label{fig:arch}
    \vspace{-3mm}
\end{figure}

\begin{figure}[!t]
\centering
\setlength{\fboxsep}{0pt}
\newcommand{\sramimg}[2]{\begin{minipage}[t]{0.34\linewidth}\centering
\fbox{\includegraphics[width=\dimexpr\linewidth-2\fboxrule\relax]{#1}}\\[1pt]
{\footnotesize #2}\end{minipage}}
\sramimg{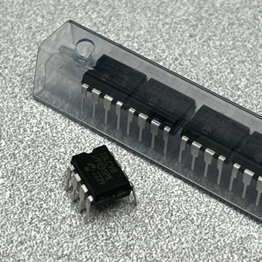}{(i) 23LCV1024 SRAM}\hspace{0.06\linewidth}
\sramimg{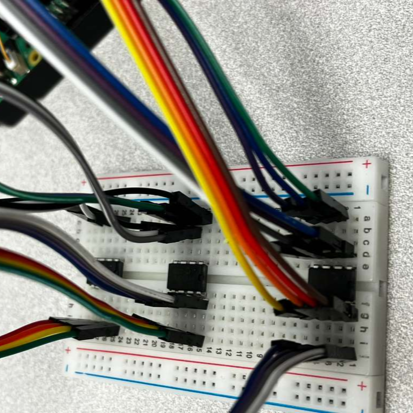}{(ii) Three SRAMs per node}\\[4pt]
\sramimg{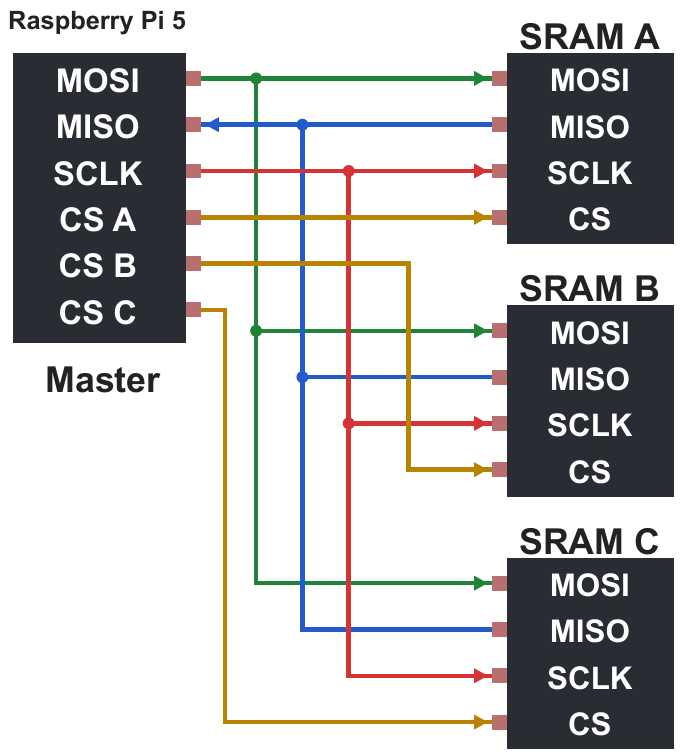}{(iii) Shared SPI bus}\hspace{0.06\linewidth}
\sramimg{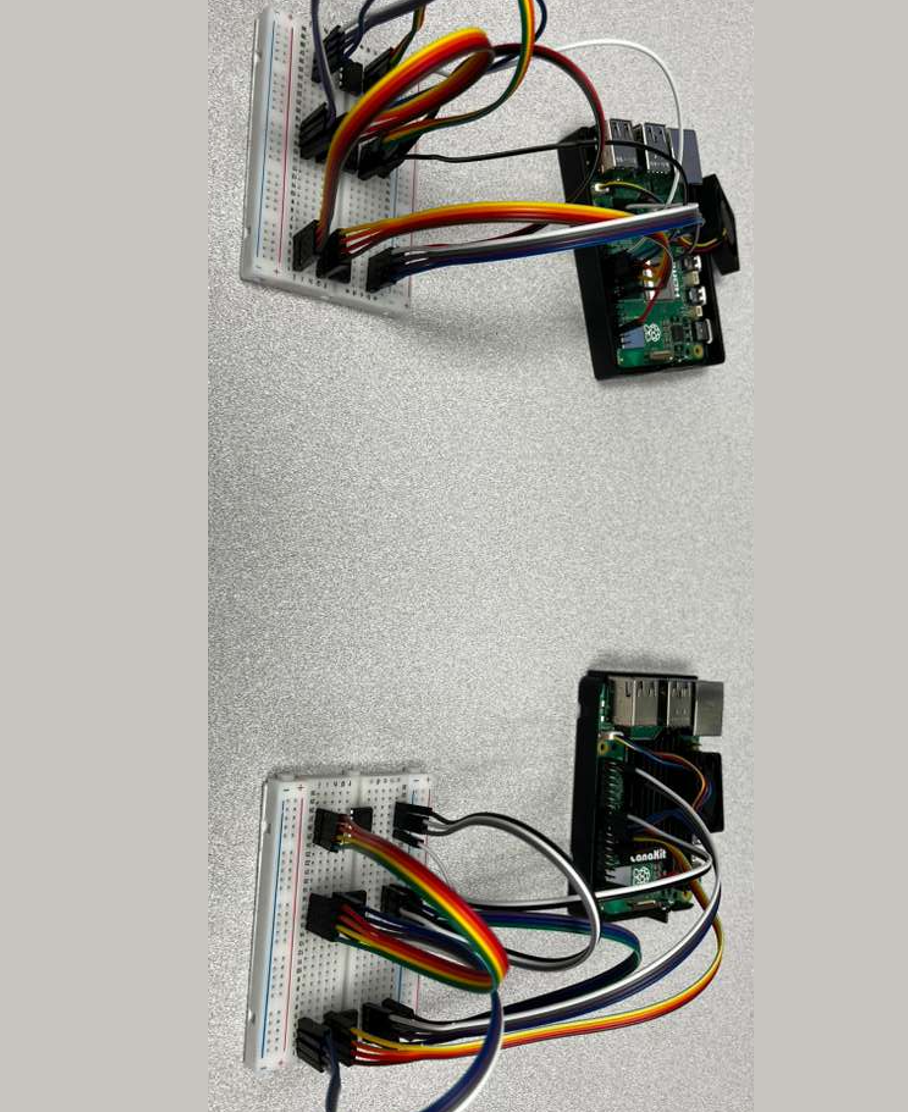}{(iv) Nodes A and B}
\caption{SRAM PUF components used by the two edge devices. Panel (iii) shows the shared MOSI, MISO, SCLK, VCC, and GND connections, with a separate chip select for each SRAM.}
\label{fig:sram}
\vspace{-3mm}
\end{figure}

The gateway connections within the testbed are shown in Fig.~\ref{fig:arch}. Node A is a Raspberry Pi 5 positioned beside the relay. It receives C37.118 frames over TCP, encrypts them individually, and sends them across the network. A second Raspberry Pi 5, Node B, operates at the PDC side, where it verifies and decrypts incoming frames before forwarding the original C37.118 data. Each node has three Microchip 23LCV1024 SRAMs connected through a shared SPI bus and a switched power supply, as illustrated in Fig.~\ref{fig:sram}. A laptop performs the TTP functions. 
During enrollment, the SRAMs are power-cycled to create a stability mask array, and collect error correction data.
Responses are then extracted with the DUFT mechanism~\cite{imam2026duft}, which are later used during authentication.

\subsection{Test Scenarios}
The evaluation comprised three runs. T1 started with 20 consecutive key setups and then streamed data for 600~s without attacks, renewing keys every 60~s. In T2, streaming continued for 180~s while Node A inserted forged records every 10 frames. T3 tested key setup on a third Raspberry Pi loaded with a copy of Node A's SD card but fitted with different SRAMs.

\section{Results and Analysis}\label{sec:results}

\subsection{Measurement Accuracy}
During T1, Node A received a single configuration frame and 36,000 data frames. Consecutive PMU time tags were separated by approximately 16.667~ms, and no frames were missing. Node B accepted every data frame, with all 36,000 recovered frames matching the relay output byte for byte. Thus, the phasor, frequency, and ROCOF values delivered at the PDC side were identical to those in the unprotected stream.

\subsection{Computational and Communication Overhead}
Table~\ref{tab:timing} reports median processing times to describe typical performance while limiting the influence of occasional operating-system scheduling delays. Encryption at Node A took a median of 64.0~$\mu$s, while decryption at Node B took 22.6~$\mu$s. The median combined time for encryption and decryption was 89.9~$\mu$s, or 0.54\% of the 16.7~ms reporting interval. Total frame handling across both gateways added approximately 0.32~ms per frame, equivalent to 1.92\% of the reporting interval. These measurements exclude end-to-end network latency, and the reported medians do not establish whether every frame met its deadline.

\begin{table}[!t]
\centering
\caption{Median Processing Cost on the Edge Devices (Run T1)}
\label{tab:timing}
\footnotesize
\begin{tabular*}{\columnwidth}{@{\extracolsep{\fill}}lc@{}}
\toprule
\textbf{Quantity} & \textbf{Median} \\
\midrule
\multicolumn{2}{@{}l}{\textit{Per frame (36,000 data frames)}} \\
AES-GCM encryption, device A & 64.0~$\mu$s \\
AES-GCM decryption, device B & 22.6~$\mu$s \\
Encryption + decryption & 89.9~$\mu$s \\
Time inside device A (receive to send) & 68.8~$\mu$s \\
Time inside device B (receive to forward) & 254.3~$\mu$s \\
\midrule
\multicolumn{2}{@{}l}{\textit{Per key setup (30 setups, renewal every 60~s)}} \\
Session key establishment, device A & 98.4~ms \\
PUF response regeneration, device A & 4.2~ms \\
\bottomrule
\end{tabular*}
\vspace{-3mm}
\end{table}

\begin{figure}[!t]
    \centering
    \includegraphics[width=0.95\linewidth]{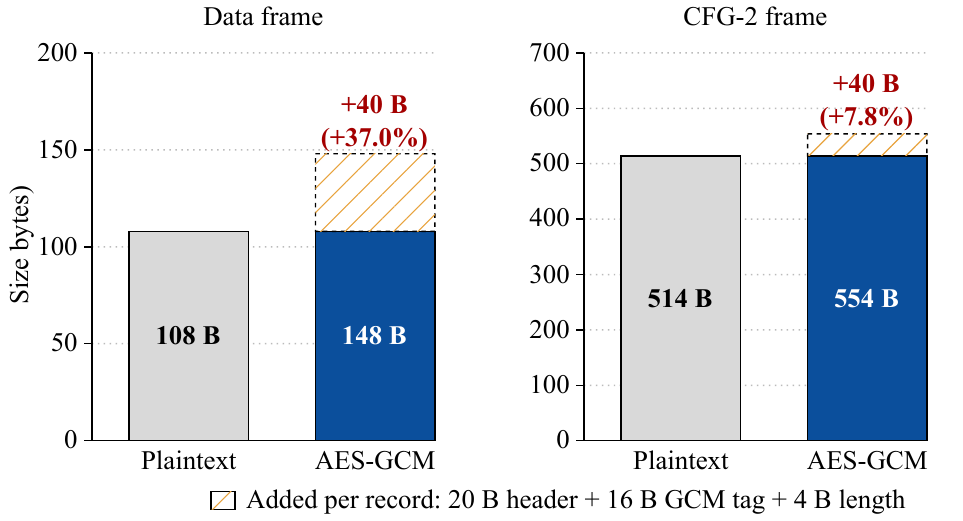}
    \caption{On-wire C37.118 frame sizes measured in T1, before and after AES-GCM protection.}
    \label{fig:size}
    \vspace{-3mm}
\end{figure}

Key setup costs are also included in Table~\ref{tab:timing}. Session key establishment required a median of 98.4~ms, of which 4.2~ms was used to regenerate the PUF response. SPI reads accounted for most of the regeneration time. Much of the rest of the setup time involved waiting for messages passed through the TTP, including a fixed 50~ms thread handoff in the current implementation. Key setup takes place at startup and subsequently at 60~s intervals. Renewal caused no frame losses or rejections. Protection introduces 40 bytes per record, comprising a 20-byte header, a 16-byte GCM tag, and a 4-byte length field. Consequently, a 108-byte data frame becomes a 148-byte protected record, while a 514-byte configuration frame becomes a 554-byte record, as shown in Fig.~\ref{fig:size}.

\subsection{Security Evaluation}
Run T2 tested configuration tampering, time-tag modification, bit flips, and replay, including replay over a new TCP connection. Run T3 tested device cloning using a copied SD card. Table~\ref{tab:attacks} reports the rejection results.The attacks tested in T2 and T3 are listed in Table~\ref{tab:attacks}. All 1,710 forged records were rejected by Node B. Modified records failed GCM tag verification, and replayed records failed the counter check. Meanwhile, every one of the 10,800 genuine frames arrived intact and unchanged. In T3, the cloned gateway failed to unwrap the session key on all 20 attempts. The raw bit patterns of different SRAMs differ by approximately 43\%, which exceeds the error-correcting code's correction capability.

\begin{table}[b]
\centering
\caption{Attacks Injected on the HIL Testbed}
\label{tab:attacks}
\resizebox{\columnwidth}{!}{%
\begin{tabular}{@{}llll@{}}
\toprule
\textbf{Attack (run)} & \textbf{Defense} & \textbf{Reject reason} & \textbf{Rejected} \\
\midrule
Forged CFG-2, scale factor $\times$2 (T2) & GCM tag & tag failure & 20/20 \\
FRACSEC shifted by 2~ms (T2) & GCM tag & tag failure & 90/90 \\
Bit flip in data frame or tag (T2) & GCM tag & tag failure & 500/500 \\
Byte-exact record replay (T2) & Frame counter & stale counter & 100/100 \\
Replay on a new TCP connection (T2) & Persistent counter & stale counter & 1,000/1,000 \\
Cloned SD card, other SRAMs (T3) & PUF-wrapped key & Ascon tag failure & 20/20 \\
\midrule
\multicolumn{4}{@{}l}{Forged records accepted 0; genuine frames lost 0 of 10,800} \\
\bottomrule
\end{tabular}%
}
\vspace{-3mm}
\end{table}

\subsection{PUF Metrics}
Room-temperature SRAM measurements are presented in Table~\ref{tab:puf}. Raw bit patterns from different chips differed by 42.85\%, approaching the ideal value of 50\%. Repeated reads from the same chip, however, differed by 8.78\%, confirming the need to exclude unstable cells. With masking applied, none of the blocks in 100,352 bench reads had more than two bit errors, below the BCHH code's four-bit correction limit. All key setups in T1 and T2 reconstructed the correct response, and no block required more than three corrections. On one device, responses generated from 200 distinct challenges differed by 50.0\% of bits, consistent with independent responses.

\begin{table}[t]
\centering
\caption{SRAM Fingerprint Metrics (23LCV1024, Room Temperature)}
\label{tab:puf}
\footnotesize
\setlength{\tabcolsep}{4pt}
\renewcommand{\arraystretch}{1.2}
\begin{tabular}{@{}>{\raggedright\arraybackslash}p{0.34\columnwidth}>{\raggedright\arraybackslash}p{0.30\columnwidth}>{\centering\arraybackslash}p{0.27\columnwidth}@{}}
\toprule
\textbf{Metric} & \textbf{Data set} & \textbf{Value (ideal)} \\
\midrule
Intra-chip HD, raw & 99 re-reads & $8.78 \pm 0.54$\% (0\%) \\
Inter-chip HD, raw & 276 pairs, 24 chips & $42.85 \pm 0.95$\% (50\%) \\
Bit errors per masked block & 100,352 reads & max 2, 93.2\% error-free \\
Pairwise Response HD, 128-bit $R$ & 200 challenges, one device & $50.0 \pm 4.4$\% (50\%) \\
\bottomrule
\end{tabular}
\vspace{-3mm}
\end{table}

\section{Discussion}\label{sec:disc}

\subsection{Scalability}
The measurements in Section~\ref{sec:results} can be extrapolated to other reporting rates if the processing time per frame is assumed to remain constant. The overhead rises with the reporting rate but remains small. At 120~frames/s, median cryptographic processing occupies 1.08\% of the reporting interval, while encryption consumes less than 1\% of a single processor core. For 100 PMUs, the additional traffic is below 4~Mb/s, imposing a small load on a 100~Mb/s Ethernet link.

\subsection{Deployment and Operation}
By restoring standard C37.118 frames at the PDC side, the gateways allow protection to be introduced into an existing synchrophasor network while retaining its PMUs and PDCs. Commissioning involves enrolling each gateway's SRAMs once and registering the enrollment data with the TTP. The device requires neither a certificate nor a key file. Deleting the TTP entry for a stolen or retired gateway prevents that gateway from receiving further session keys.

The receiving gateway discards frames that fail verification. An attack on the protected link therefore presents the PDC with missing data instead of an incorrect measurement. PDCs already accommodate missing frames, and short gaps can be recovered~\cite{gao2016missing}.

\subsection{Future Extensions}
Further work could evaluate multiple PMUs communicating through a production PDC. Another extension would introduce an ephemeral key exchange between the gateways, authenticated using the session key. This would provide forward secrecy~\cite{rfc8446}, protecting earlier traffic even if the responses enrolled at the TTP were later exposed. Power-cycling the SRAMs during every key renewal would also allow each session to use a new power-up state. The resulting renewal delay would be approximately 2~s, with the existing key continuing to protect traffic during that period. The error-correcting code could additionally be adjusted to the measured error rate to preserve more response entropy~\cite{delvaux2015helper}. These extensions are outside the scope of the present study.

\section{Conclusion}\label{sec:concl}
This paper presented a PMU security gateway whose identity is established by an SRAM physical unclonable function, without relying on a key stored in memory. The gateway uses its PUF response to recover session keys and then encrypts and authenticates every synchrophasor frame, including configuration information and time tags. Standard frames are restored before delivery to the PDC. Protection operates between the two gateways, allowing existing PMUs and PDCs to remain in service without modification. Copying the gateway image does not reproduce the identity of the enrolled hardware.

Evaluation on the HIL testbed demonstrated that this protection can operate on a live synchrophasor stream with little impact on reporting. Every frame was delivered unchanged through repeated key renewals. Median cryptographic processing took 0.54\% of the reporting interval, while total gateway handling added approximately 0.32~ms per frame. Background key renewal maintained uninterrupted transmission. All tested tampering and replay  attempts were rejected before reaching the PDC. The tests showed that the gateway prevented the device with the copied SD card from obtaining the session key. The findings support hardware-rooted identity as a practical means of adding security to existing wide-area monitoring systems.

\section{Acknowledgement}
This material is based upon work supported by the U.S. Department of Energy, Office of Cybersecurity, Energy Security, and Emergency Response (CESER), under Award Number DE-CR0000050. Generative AI tools were used to assist with wording, clarity, and presentation. The authors developed, reviewed, and validated all scientific ideas, technical content, analyses, and interpretations.

\bibliographystyle{IEEEtran}
\bibliography{cited_references}
\end{document}